\documentclass[10pt,twocolumn,letterpaper]{article}
\usepackage[margin=0.85in,columnsep=0.25in]{geometry}
\usepackage{times}
\usepackage{amsmath,amssymb}
\usepackage{booktabs,graphicx,multirow,placeins}
\usepackage[font=small,labelfont=bf]{caption}
\usepackage[numbers,sort&compress]{natbib}
\usepackage{xcolor}
\definecolor{linkblue}{rgb}{0.12,0.30,0.56}
\usepackage[colorlinks,allcolors=linkblue]{hyperref}

\usepackage{amsmath,amsfonts,bm}

\def\eqref#1{equation~\ref{#1}}

\def\1{\bm{1}}

\DeclareMathAlphabet{\mathsfit}{\encodingdefault}{\sfdefault}{m}{sl}
\SetMathAlphabet{\mathsfit}{bold}{\encodingdefault}{\sfdefault}{bx}{n}

\title{FlowSeed: Continuous-Time Contrast-Enhanced CT Synthesis via Organ-Aware Gaussian-Weighted Residual Splatting}
\author{Zishuo Wan \qquad Dawei Ding\\[3pt]
    \small University of Science and Technology Beijing}
\date{}
\hypersetup{pdftitle={FlowSeed: Continuous-Time Contrast-Enhanced CT Synthesis via Organ-Aware Gaussian-Weighted Residual Splatting},pdfauthor={Zishuo Wan, Dawei Ding}}
\newcommand{\method}{FlowSeed}

\begin{document}
\maketitle

\begin{abstract}
Multiphase contrast-enhanced computed tomography (CECT) sparsely samples a continuous, organ-dependent enhancement process. However, existing synthesis methods treat arterial, venous, and delayed scans as discrete targets and reconstruct anatomy already available in non-contrast CT (NCCT). We introduce \method, a continuous-time residual contrast-rendering framework that retains NCCT as the anatomical base and renders only its time-dependent enhancement. \method{} uses soft organ maps to route time-conditioned affine modulation at each voxel. A slice-aware Gaussian residual decoder then predicts intensity, opacity, axis-aligned scale, and center offset to render enhancement onto queried axial slices. Physiology-inspired ordinal constraints regularize liver and aortic enhancement, while a conditional PatchGAN provides adversarial supervision for local appearance fidelity. On held-out MCT-LTDiag studies, \method{} reduces mean absolute error by 6.7--18.8\% relative to the strongest comparator across three anatomical groups. On external WAW-TACE data, it achieves the lowest mean absolute error and highest SSIM in all groups. Ablations support the contributions of organ-aware temporal routing and Gaussian-weighted residual decoding. Dense-query visualizations further show that \method{} can synthesize continuous enhancement sequences with distinct organ-dependent responses across time.
\end{abstract}

\section{Introduction}
\label{sec:introduction}

Contrast-enhanced computed tomography reveals vascular structures, organ perfusion, and phase-dependent lesion appearance. A multiphase study samples this process at a few conventional points, commonly described as arterial, portal venous, and delayed phases~\citep{singal2023aasld}. These acquisitions increase radiation exposure and require iodinated contrast~\citep{smithbindman2015radiation,vandermolen2025hypersensitivity}. Their timing also follows protocol-level conventions, although contrast transport varies with patient physiology and acquisition conditions~\citep{alyaninezhad2026contrast}. Synthesizing enhancement from a single NCCT could reduce dependence on additional acquisitions and permit retrospective exploration of virtual timepoints that were not captured clinically.

Current NCCT-to-CECT synthesis methods largely inherit the formulation of image-to-image translation~\citep{zhong2025ckap}. Conditional adversarial models generate a target domain from a source image~\citep{isola2017pix2pix}, while recent CT-specific methods improve structural preservation~\citep{chen2024maformer} or use diffusion models to capture cross-phase relationships~\citep{zheng2025cfps,zhu2025csgen,liu2025smile}. These approaches have advanced phase-specific synthesis, but two limitations remain. First, a phase label collapses a broad and continuous range of acquisition times into one category. This is especially restrictive for delayed scans, whose timing can vary by several minutes. Second, full-volume generation asks the model to reconstruct anatomy already present in the NCCT. This entangles anatomical preservation with contrast prediction and can expose supervision to residual mismatch between scans.

\begin{figure*}[!t]
    \centering
    \includegraphics[width=\textwidth]{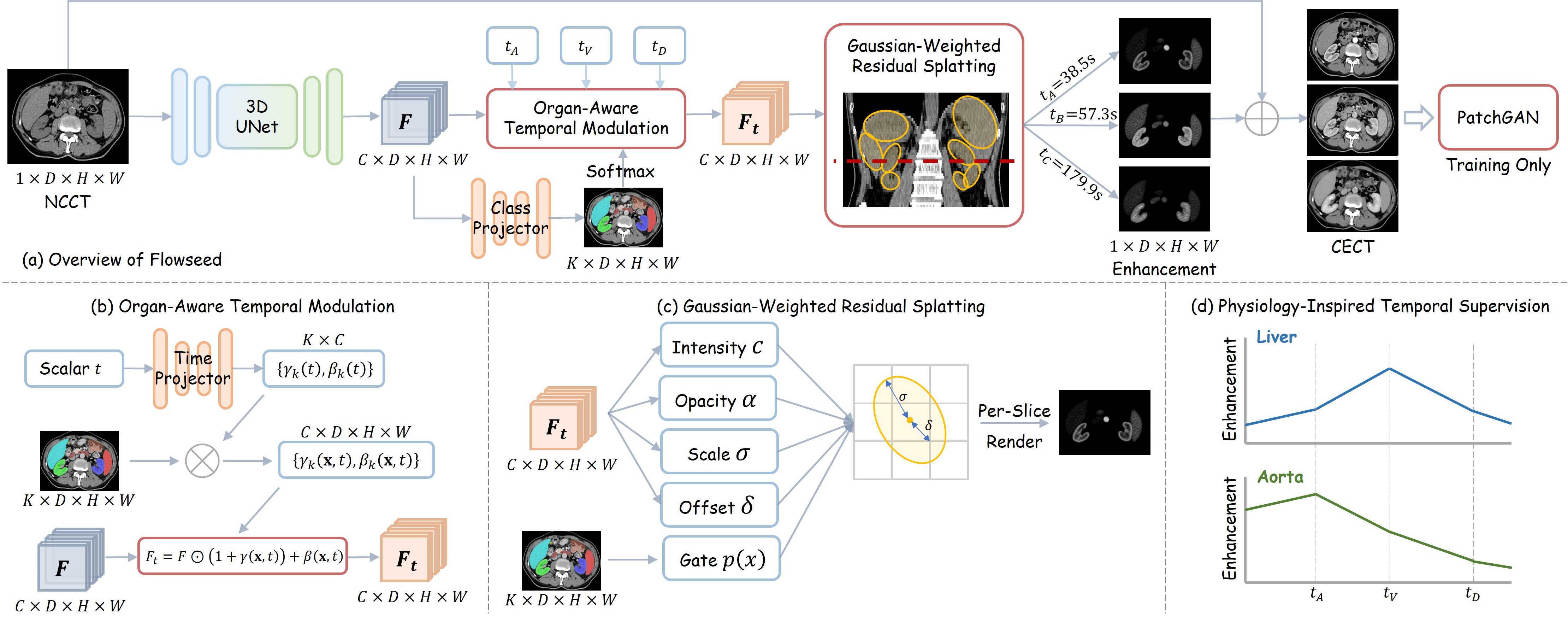}
    \caption{Overview of \method. (a) A shared 3D U-Net encodes NCCT $X$ into the anatomical feature
    field $F$ and predicts soft organ probabilities. Query times use the same
    organ-aware modulation and Gaussian-weighted residual-splatting decoder to
    produce enhancement volumes, which are added to $X$. The conditional
    PatchGAN is used only during training. (b) A scalar time produces
    class-specific affine parameters that are spatially blended by the soft
    organ probabilities to obtain $F_t$. (c) Four dense heads predict intensity
    $c_i$, opacity $\alpha_i$, axis-aligned scale $\boldsymbol{\sigma}_i$, and
    center offset $\boldsymbol{\delta}_i$. The target-organ gate $p_i$ and
    slice-aware renderer assemble the residual enhancement. (d) Reference-time
    renderings impose physiology-inspired ordinal relations for liver and aorta.}
    \label{fig:overview}
\end{figure*}

We instead formulate CECT synthesis as continuous-time residual contrast rendering (Figure~\ref{fig:overview}). The NCCT supplies the anatomical base, and the model predicts only its non-negative contrast increment. A soft anatomical map routes organ-specific temporal modulation, allowing the same time to produce different responses in liver parenchyma, kidneys, and vessels. The resulting time-modulated features define the intensity, opacity, axis-aligned scales, and center offsets of dense residual splats. Gaussian splatting was originally developed as an explicit representation for efficient scene rendering~\citep{kerbl2023gaussian}. However, unlike conventional Gaussian splatting, which optimizes an explicit primitive set for each scene, we predict its residual-splat parameters directly from the input NCCT and query time in a single feed-forward pass. Viewed through this rendering geometry, each axial coordinate defines a parallel query plane through the 3D anatomical field. Whereas scene Gaussians carry RGB appearance for camera-view rendering, our residual splats carry view-independent scalar contrast increments that are accumulated on the queried CT slice. The name \method{} reflects this intuition: the Gaussian kernels act as local contrast seeds whose time-conditioned contributions evoke enhancement flowing through vessels and organs. Adding the accumulated contrast field to the NCCT preserves the input anatomy by construction.

We make three contributions. First, to the best of our knowledge, \method{} is the first work to explore continuous-time, whole-abdomen CECT synthesis from NCCT, treating post-injection time as a directly queryable input rather than reducing enhancement to three categorical phases. Our organ-aware temporal modulation transforms a shared anatomical representation using spatially routed, organ-specific dynamics. Second, we propose an end-to-end, feed-forward Gaussian-weighted residual splatting decoder that directly predicts the complete splat parameter field from time-modulated volumetric features, giving time control over both contrast magnitude and spatial distribution without per-scene optimization. Third, we introduce a physiology-inspired temporal objective that constrains liver and aortic enhancement through reference-time renderings. On the registered MCT-LTDiag test set, the complete framework outperforms other methods across all reported anatomical groups and metrics. Dense queries show distinct kidney, liver, and vascular responses to the time input, a capability unavailable to existing methods.

The code will be made publicly available upon acceptance.

\section{Related Work}
\label{sec:related}

\subsection{Contrast-enhanced CT synthesis}

General paired translation methods such as Pix2Pix~\citep{isola2017pix2pix} learn a conditional mapping with reconstruction and adversarial objectives, but assume that source and target pixels are well aligned. Abdominal multiphase CT violates this assumption because respiration, bowel motion, and patient repositioning cause residual differences even after preprocessing. Structure-aware CT translation methods introduce anatomical masks or invariant objectives~\citep{chen2024maformer}. SMILE uses anatomy-aware diffusion and supervision designed to avoid unnecessary changes outside clinically relevant regions~\citep{liu2025smile}. These methods emphasize structural fidelity, but generate a finite set of target phases.

Multiphase synthesis requires temporal coordination. CSGen uses phase-causal and spatiotemporal modeling to jointly synthesize the conventional enhanced phases~\citep{zhu2025csgen}, while CFPS-Diff models ordered phase transitions and cross-phase specificity within a conditional diffusion framework~\citep{zheng2025cfps}. Both use categorical phase representations. We condition directly on elapsed post-injection time and learn one continuous function whose organ-specific response can be queried between conventional acquisitions.

\subsection{Gaussian representations and conditional modulation}

3D Gaussian Splatting represents a scene with explicit primitives and a differentiable renderer~\citep{kerbl2023gaussian}. GaSpCT adapts this representation to synthesize CT projection views from limited projection data~\citep{nikolakakis2024gaspct}. Conventional 3D Gaussian splatting optimizes its primitive parameters separately for each scene. In contrast, our method directly predicts a patient-space contrast increment from NCCT and accumulates dense, Gaussian-weighted residual contributions on parallel axial query planes. The decoder anchors candidate splats to an anatomical lattice and gates them by predicted organ probability and opacity.

Our temporal conditioning is related to feature-wise affine modulation~\citep{perez2018film} and spatially adaptive conditioning~\citep{park2019spade}. The distinction is that a scalar time produces separate parameters for every anatomical class, while a predicted soft organ map blends them at each voxel. Modulation precedes splat-parameter prediction, so time changes intensity, opacity, scale, and center position throughout the rendered field.

\section{Method}
\label{sec:method}

\subsection{Problem formulation}

Let $Y(t)\in\mathbb{R}^{1\times D\times H\times W}$ denote a
patient-specific CECT volume at post-injection time $t$,
and let $X$ denote the corresponding NCCT volume. After
registration and resampling, $X$ and each observed target $Y(t_m)$ share the
same patient coordinate system. A conventional multiphase study provides only
a few samples $\{Y(t_m)\}$, typically from the arterial, venous, and delayed
phases, although contrast enhancement evolves continuously between these
acquisitions.

Our goal is to learn one conditional mapping
\begin{equation}
    \mathcal{G}_{\theta}:(X,t)\mapsto\widehat{Y}_{\theta}(t),
\end{equation}
whose parameters are shared across all observed phases and query times. During training, the same model
is supervised at the recorded times $t_m$ available for each study. At
inference, it can be evaluated at any query time within the modeled interval.
This shared scalar-time parameterization captures within-phase timing variation
and provides one directly queryable function across the conventional phases.

Because the NCCT already contains the patient anatomy, we factor both the
target and its prediction into an anatomical base and a time-dependent
contrast increment:
\begin{equation}
    \begin{aligned}
    Y(t)&=X+\Delta C(X,t),\\
    \widehat{Y}_{\theta}(t)&=X+\widehat{\Delta C}_{\theta}(X,t).
    \end{aligned}
    \label{eq:residual}
\end{equation}
The predicted contrast increment is constrained to be non-negative. The model
learns the enhancement field rather than reconstructing
the complete CT appearance at every time. For an axial coordinate $z_q$, the
renderer produces the residual slice
$\widehat{\Delta C}_{\theta,q}(X,t)$, which is added to the corresponding NCCT
slice $X_q$. Stacking the queried slices forms
$\widehat{Y}_{\theta}(t)$. The following sections describe how anatomy routes
the temporal conditioning and how the resulting residual field is rendered.

\subsection{Anatomy encoding and organ-aware temporal modulation}

A 3D residual U-Net~\citep{isensee2021nnunet} encodes $X$ and returns a full-resolution feature field $F\in\mathbb{R}^{C\times D\times H\times W}$. An auxiliary $1\times1\times1$ convolution predicts logits for $K=43$ segmentation classes: background and 42 anatomical labels from masks generated with TotalSegmentator v2~\citep{wasserthal2023totalsegmentator}. Their softmax probabilities are denoted by $S_k(\mathbf{x})$ at voxel $\mathbf{x}$. Appendix Table~\ref{tab:label-map} lists the complete label map.

An MLP maps $t$ to one scale and shift vector for every class:
\begin{equation}
    \begin{gathered}
    \{\gamma_k(t),\beta_k(t)\}_{k=0}^{K-1}=\operatorname{MLP}(t),\\
    \gamma_k(t),\beta_k(t)\in\mathbb{R}^{C}.
    \end{gathered}
\end{equation}
The soft anatomical probabilities spatially route these parameters:
\begin{equation}
\begin{aligned}
    \bigl(\gamma(\mathbf{x},t),\beta(\mathbf{x},t)\bigr)
      &= \sum_{k=0}^{K-1}S_k(\mathbf{x})
         \bigl(\gamma_k(t),\beta_k(t)\bigr), \\
    F_t(\mathbf{x}) &= F(\mathbf{x})\odot\left(1+\gamma(\mathbf{x},t)\right)+\beta(\mathbf{x},t).
\end{aligned}
\label{eq:modulation}
\end{equation}
This operation preserves one shared anatomical encoding while allowing different structures to follow different time-dependent transformations.

\subsection{Time-conditioned Gaussian-weighted residual splatting}

We interpret each normalized axial coordinate $z_q$ as a parallel query plane through the 3D residual-enhancement field. In place of the RGB appearance used in scene rendering, each candidate residual splat carries a view-independent scalar contrast intensity $c_i$. Its spatial Gaussian weights determine its contribution to the queried CT slice. Four convolutional heads transform $F_t$ into a dense set of these candidate splats. At lattice location $i$, the model predicts contrast intensity $c_i$, opacity $\alpha_i$, axis-aligned scale $\boldsymbol{\sigma}_i$, and center offset $\boldsymbol{\delta}_i$:
\begin{equation}
\begin{aligned}
 c_i &= \operatorname{softplus}(h_c(F_t)_i), \\
 \alpha_i &= \operatorname{sigmoid}(h_\alpha(F_t)_i), \\
 \boldsymbol{\sigma}_i &= 0.05+0.5\operatorname{sigmoid}(h_\sigma(F_t)_i), \\
 \boldsymbol{\delta}_i &= 0.5\tanh(h_\delta(F_t)_i).
\end{aligned}
\end{equation}
The four prediction heads are shared across patients and produce the complete parameter field directly from $F_t$, so inference requires no patient-specific fitting.

Let $\mathcal{O}$ be the contrast-relevant classes, with label indices $\{1,2,3,5,7,8,9,25,\ldots,42\}$, and let $p_i=\sum_{k\in\mathcal{O}}S_k(i)$. We gate intensity and opacity separately as $\widetilde{c}_i=p_i c_i$ and $\widetilde{\alpha}_i=p_i\alpha_i$. Intensity gating limits residual magnitude outside the target anatomy, while opacity gating controls candidate retention and accumulated contribution. The splat center is $\boldsymbol{\mu}_i=\mathbf{g}_i+\boldsymbol{\delta}_i$, where $\mathbf{g}_i$ is a normalized voxel-grid coordinate. All four parameter fields depend on $F_t$ and time.

For an axial slice at normalized coordinate $z_q$, let $\mathcal{A}_q$ be the candidates satisfying $|\mu_{i,z}-z_q|<3\sigma_{i,z}$ and $\widetilde{\alpha}_i>0.05$. Their through-plane weight is
\begin{equation}
 w^z_{iq}=\exp\left(-\frac{(\mu_{i,z}-z_q)^2}{2(\sigma_{i,z}^2+\epsilon)}\right).
\end{equation}
For in-plane accumulation, the normalized center is mapped to raster coordinates as $r_{i,y}=(\mu_{i,y}+1)(H-1)/2$ and $r_{i,x}=(\mu_{i,x}+1)(W-1)/2$. Let $\mathcal{N}_i$ denote the $3\times3$ integer stencil centered at the rounded raster location. Define the in-plane weight
\begin{equation}
 w^{xy}_i(\mathbf{u})=
 \exp\left[-\frac{1}{2}\sum_{a\in\{x,y\}}
 \frac{(u_a-r_{i,a})^2}{\sigma_{i,a}^2+\epsilon}\right]
 \mathbb{I}[\mathbf{u}\in\mathcal{N}_i].
\end{equation}
The rendered residual is the weighted sum of retained candidates:
\begin{equation}
 \widehat{\Delta C}_{\theta,q}(X,t;\mathbf{u})=
 \sum_{i\in\mathcal{A}_q}
 \widetilde{c}_i\widetilde{\alpha}_i w^z_{iq}w^{xy}_i(\mathbf{u}).
 \label{eq:splat}
\end{equation}
The fixed stencil bounds each candidate's in-plane support to a local $(3\times3)$ neighborhood around its predicted raster center. The scales $\sigma_{i,y}$ and $\sigma_{i,x}$ modulate the Gaussian weights within this neighborhood, while the center offset can move the contribution away from its lattice anchor. 
The resulting operation is a local Gaussian-weighted scatter decoder: each dense lattice candidate predicts its destination, intensity, opacity, and axis-specific scales, and its contribution is accumulated by scatter addition. 
In contrast to a stationary convolution kernel, these destinations and weights vary spatially and with query time. As a result, camera projection, visibility ordering, and view-dependent appearance used in scene-rendering 3DGS are outside this slice-query formulation.

\subsection{Learning objectives}

Training samples axial slices containing target organs. Let $\Omega$ denote
the sampled pixel domain and $\Omega_T\subset\Omega$ the pixels whose labels
belong to $\mathcal{O}$. Reconstruction is evaluated on the synthesized CECT,
$\widehat{Y}_q=X_q+\widehat{\Delta C}_{\theta,q}$:
\begin{equation}
 \mathcal{L}_{1}=\frac{1}{|\Omega_T|}
 \sum_{\mathbf{u}\in\Omega_T}
 \left|\widehat{Y}_q(\mathbf{u})-Y_q(\mathbf{u})\right|.
\end{equation}
The image objective combines this reconstruction term with a gradient-difference
loss used in medical image synthesis~\citep{nie2018medical}, weak residual
shrinkage inside $\Omega_T$, stronger suppression outside $\Omega_T$, and
cross-entropy supervision for the organ map:
\begin{equation}
\begin{aligned}
 \mathcal{L}_{\mathrm{img}}={}&
 \lambda_{\mathrm{rec}}\mathcal{L}_{1}+
 \lambda_{\mathrm{grad}}\mathcal{L}_{\mathrm{grad}}+\\
 &\lambda_{\mathrm{in}}\mathcal{L}_{\mathrm{sparse,in}}+
 \lambda_{\mathrm{out}}\mathcal{L}_{\mathrm{sparse,out}}+\\
 &\lambda_{\mathrm{seg}}\mathcal{L}_{\mathrm{seg}}.
\end{aligned}
\end{equation}
Appendix~\ref{app:training-objective} gives the exact definitions of these
regularizers.

Let $(t_A,t_V,t_D)$ denote the corresponding model inputs, and $E_o(t)$ be the mean rendered increment in organ $o$.
We impose
\begin{equation}
\begin{aligned}
 \mathcal{L}_{\mathrm{liver}} &={}
 [E_{\mathrm{liver}}(t_A)-E_{\mathrm{liver}}(t_V)+m]_+ +\\
 & [E_{\mathrm{liver}}(t_D)-E_{\mathrm{liver}}(t_V)+m]_+, \\
 \mathcal{L}_{\mathrm{aorta}} &={}
 [E_{\mathrm{aorta}}(t_V)-E_{\mathrm{aorta}}(t_A)+m]_+ +\\
 & [E_{\mathrm{aorta}}(t_D)-E_{\mathrm{aorta}}(t_V)+m]_+,
\end{aligned}
\end{equation}
where $[\cdot]_+$ is ReLU and $m=0.03$ in normalized intensity units (approximately 9.6 HU). The complete model also uses a conditional 2D PatchGAN~\citep{isola2017pix2pix} to encourage local appearance fidelity. The discriminator receives the NCCT slice together with either the organ-masked real or synthesized CECT slice. The resulting least-squares generator loss is $\mathcal{L}_{\mathrm{adv}}$. The complete objective is
\begin{equation}
 \mathcal{L}=\mathcal{L}_{\mathrm{img}}+
 \lambda_{\mathrm{temp}}(\mathcal{L}_{\mathrm{liver}}+\mathcal{L}_{\mathrm{aorta}})+
 \lambda_{\mathrm{adv}}\mathcal{L}_{\mathrm{adv}}.
\end{equation}

\begin{table*}[t]
\caption{Comparison on the MCT-LTDiag test set. Values are macro-averaged over organs within each anatomical group. Best and second-best values are bold and underlined, respectively.}
\label{tab:main}
\centering
\resizebox{\textwidth}{!}{%
\begin{tabular}{llccccc}
\toprule
Group & Method & MAE (HU) $\downarrow$ & RMSE (HU) $\downarrow$ & PSNR-ST (dB) $\uparrow$ & SSIM $\uparrow$ & Mean-HU CCC $\uparrow$ \\
\midrule
\multirow{5}{*}{Abdominal parenchyma}
& Pix2Pix & 163.41 & 179.15 & 8.45 & 0.176 & 0.012 \\
& SMILE & 99.60 & 131.36 & 12.98 & 0.408 & 0.072 \\
& MAFormer & \underline{48.48} & \underline{60.43} & \underline{17.77} & 0.451 & 0.165 \\
& CFPS-Diff & 49.87 & 62.79 & 17.29 & \underline{0.522} & \underline{0.213} \\
& \textbf{FlowSeed} & \textbf{42.50} & \textbf{54.19} & \textbf{19.46} & \textbf{0.569} & \textbf{0.270} \\
\midrule
\multirow{5}{*}{Abdominal vessels}
& Pix2Pix & 151.57 & 168.26 & 8.83 & 0.247 & 0.002 \\
& SMILE & 93.13 & 122.29 & 13.65 & 0.448 & \underline{0.193} \\
& CFPS-Diff & \underline{60.82} & \underline{72.71} & \underline{16.43} & \underline{0.572} & 0.060 \\
& MAFormer & 61.71 & 74.84 & 16.24 & 0.468 & 0.120 \\
& \textbf{FlowSeed} & \textbf{49.41} & \textbf{59.52} & \textbf{18.91} & \textbf{0.632} & \textbf{0.320} \\
\midrule
\multirow{5}{*}{Cardiothoracic vessels}
& Pix2Pix & 235.12 & 252.06 & 6.76 & 0.144 & 0.070 \\
& SMILE & 124.95 & 156.30 & 11.56 & 0.407 & $-0.129$ \\
& CFPS-Diff & 98.18 & 119.92 & 12.93 & \underline{0.473} & 0.069 \\
& MAFormer & \underline{83.42} & \underline{98.69} & \underline{14.18} & 0.419 & \underline{0.118} \\
& \textbf{FlowSeed} & \textbf{77.83} & \textbf{94.39} & \textbf{15.84} & \textbf{0.529} & \textbf{0.282} \\
\bottomrule
\end{tabular}}
\end{table*}

\begin{figure*}[!t]
    \centering
    \includegraphics[width=\textwidth]{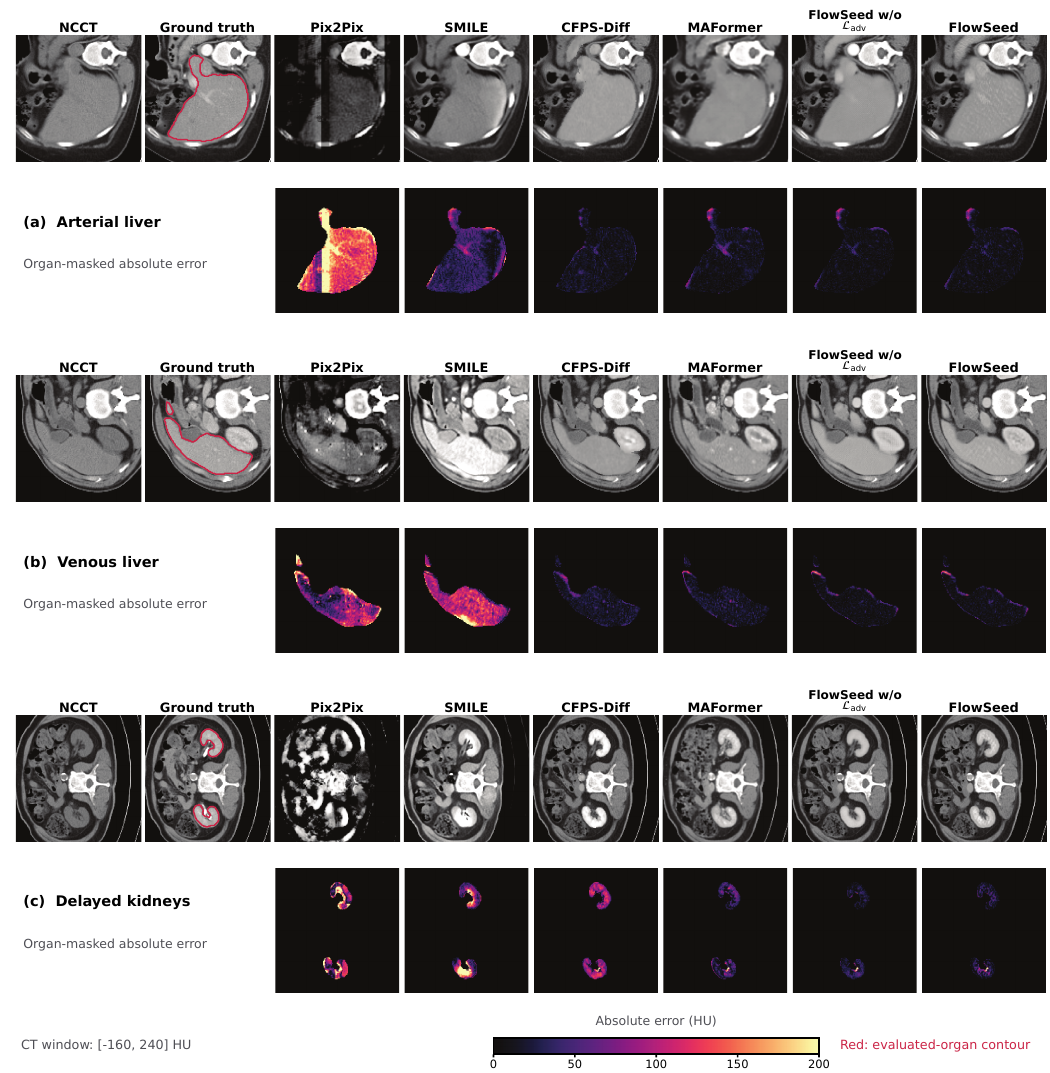}
    \caption{Qualitative comparison on MCT-LTDiag. Rows show
    arterial-liver, venous-liver, and delayed-kidney examples. Red contours identify the
    evaluated organ. The two rightmost columns compare \method{} without
    $\mathcal{L}_{\mathrm{adv}}$ and the complete model. Both receive the
    recorded time, whereas categorical baselines receive the target phase.}
    \label{fig:qualitative-main}
\end{figure*}

\begin{table*}[t]
\caption{External comparison on the full frozen WAW-TACE cohort. Each entry is MAE (HU) / SSIM / Mean-HU CCC. Best and second-best values within each metric and anatomical group are bold and underlined, respectively.}
\label{tab:waw}
\centering
\begin{tabular}{lccc}
\toprule
Method & Parenchyma & Abd. vessels & Cardiothoracic \\
\midrule
Pix2Pix & 66.89 / 0.396 / 0.048 & 264.22 / 0.521 / $-0.030$ & 182.51 / 0.567 / 0.054 \\
SMILE & 68.78 / 0.537 / 0.316 & \underline{187.59} / \underline{0.690} / \underline{0.045} & \underline{112.63} / \underline{0.740} / \underline{0.283} \\
MAFormer & \underline{40.20} / 0.519 / \underline{0.434} & 239.01 / 0.614 / $-0.013$ & 153.44 / 0.674 / 0.083 \\
CFPS-Diff & 47.13 / \underline{0.556} / 0.193 & 305.85 / 0.406 / $-0.010$ & 227.93 / 0.411 / 0.007 \\
\textbf{FlowSeed} & \textbf{30.09} / \textbf{0.657} / \textbf{0.561} & \textbf{162.61} / \textbf{0.767} / \textbf{0.058} & \textbf{87.64} / \textbf{0.847} / \textbf{0.287} \\
\bottomrule
\end{tabular}
\end{table*}

\begin{table*}[t]
\centering
\small
\caption{Ablation results. Each entry is MAE (HU) / SSIM / Mean-HU CCC. Best and second-best values within each metric and anatomical group are bold and underlined, respectively.}
\label{tab:ablation}
\begin{tabular}{lccc}
\toprule
Variant & Parenchyma & Abdominal vessels & Cardiothoracic vessels \\
\midrule
w/o temporal loss & 44.86 / 0.547 / 0.243 & 50.63 / 0.616 / 0.297 & 79.37 / 0.513 / 0.226 \\
w/o discriminator & \underline{42.88} / \textbf{0.582} / \underline{0.264} & 51.48 / \underline{0.627} / 0.315 & 79.73 / \textbf{0.530} / 0.238 \\
Global time modulation & 47.88 / 0.539 / 0.229 & 58.21 / 0.594 / 0.236 & 82.92 / 0.506 / 0.186 \\
Direct residual decoder & 48.71 / 0.538 / 0.248 & 54.88 / 0.603 / 0.242 & 82.07 / 0.516 / 0.198 \\
Fixed phase centers & 44.41 / 0.543 / 0.240 & \textbf{48.97} / 0.625 / \textbf{0.326} & \textbf{76.43} / 0.528 / \underline{0.277} \\
FlowSeed & \textbf{42.50} / \underline{0.569} / \textbf{0.270} & \underline{49.41} / \textbf{0.632} / \underline{0.320} & \underline{77.83} / \underline{0.529} / \textbf{0.282} \\
\bottomrule
\end{tabular}
\end{table*}

\begin{table}[t]
\centering
\small
\setlength{\tabcolsep}{4pt}
\caption{Evaluation results for synthesis at withheld acquisition times. Grey brackets give the signed change (recorded minus fixed). Bold denotes the better value within each interval.}
\label{tab:heldout}
\begin{tabular}{llccc}
\toprule
Interval & Conditioning & MAE (HU) $\downarrow$ & SSIM $\uparrow$ & CCC $\uparrow$ \\
\midrule
45--55 s & Fixed centers & 81.10 & \textbf{0.574} & \textbf{0.284} \\
45--55 s & FlowSeed  & \begin{tabular}[t]{@{}c@{}}\textbf{80.93}\\[-2pt]{\scriptsize\textcolor[gray]{0.45}{[-0.17]}}\end{tabular} & \begin{tabular}[t]{@{}c@{}}0.570\\[-2pt]{\scriptsize\textcolor[gray]{0.45}{[-0.003]}}\end{tabular} & \begin{tabular}[t]{@{}c@{}}0.251\\[-2pt]{\scriptsize\textcolor[gray]{0.45}{[-0.033]}}\end{tabular} \\[3pt]
\midrule
50--60 s & Fixed centers & 59.95 & 0.594 & 0.287 \\
50--60 s & FlowSeed  & \begin{tabular}[t]{@{}c@{}}\textbf{58.61}\\[-2pt]{\scriptsize\textcolor[gray]{0.45}{[-1.34]}}\end{tabular} & \begin{tabular}[t]{@{}c@{}}\textbf{0.595}\\[-2pt]{\scriptsize\textcolor[gray]{0.45}{[+0.001]}}\end{tabular} & \begin{tabular}[t]{@{}c@{}}\textbf{0.293}\\[-2pt]{\scriptsize\textcolor[gray]{0.45}{[+0.006]}}\end{tabular} \\[3pt]
\bottomrule
\end{tabular}
\end{table}

\begin{table*}[t]
\caption{Sensitivity to local oracle time search. ``Oracle'' selects the best prediction within $\pm10$ s using the target image.}
\label{tab:time}
\centering
\begin{tabular}{lccc}
\toprule
Group & MAE: recorded / oracle & PSNR-ST: recorded / oracle & CCC: recorded / oracle \\
\midrule
Parenchyma & 42.50 / 42.17 & 19.46 / 19.52 & 0.270 / 0.277 \\
Abd. vessels & 49.41 / 48.18 & 18.91 / 19.08 & 0.320 / 0.342 \\
Cardiothoracic & 77.83 / 77.18 & 15.84 / 15.94 & 0.282 / 0.289 \\
\bottomrule
\end{tabular}
\end{table*}

\begin{figure*}[!t]
    \centering
    \includegraphics[width=\textwidth]{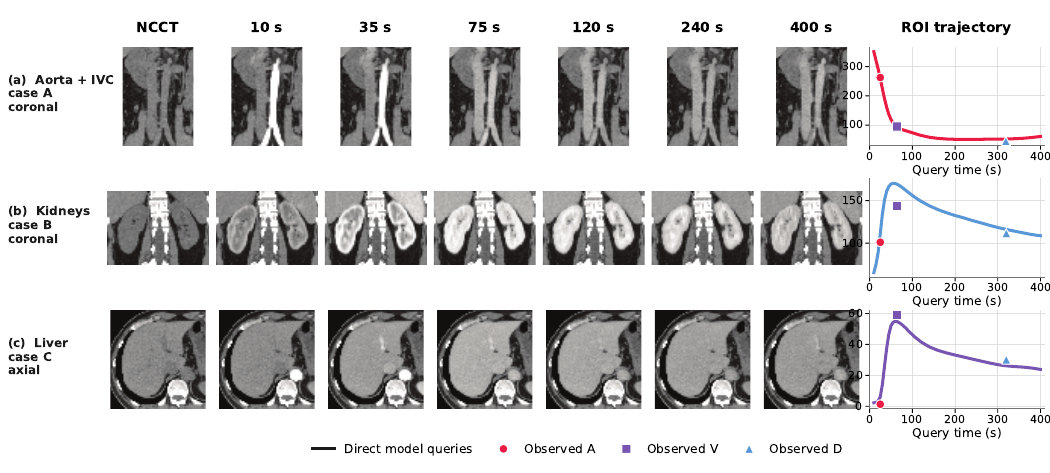}
    \caption{Dense temporal queries for anatomical visibility. Each row uses a fixed slice. Columns show the NCCT and direct model outputs at six query times. Curves report mean predicted enhancement relative to NCCT within the corresponding 3D ROI, and markers show the observed arterial (A), venous (V), and delayed (D) acquisitions at their recorded times.}
    \label{fig:temporal-main}
\end{figure*}

\section{Experiments}
\label{sec:experiments}

\subsection{Datasets and Experimental Setup}

We use three public multiphase CT datasets. MCT-LTDiag contains 517 four-phase liver-tumor studies and provides standardized registered volumes~\citep{wu2025mct}. After preprocessing and registration quality control, the patient-disjoint split contains 364 training studies and 147 held-out test studies, each with NCCT and arterial, venous, and delayed targets. UCSF RMaC contains 831 renal-mass exams with heterogeneous phase availability and per-volume registration status~\citep{larson2025ucsf}. Of these, 707 exams provide NCCT and at least one enhanced target. All 1,276 usable pairs (333 arterial, 523 venous, and 420 delayed) contribute additional training data. UCSF serves as an additional training cohort. Because official UCSF metadata do not include post-injection times, we estimate them with a gradient-boosted regressor using organ-level HU summary features. Appendix~\ref{app:training-data} gives further details. Finally, we use WAW-TACE as a generalization test set, a public multiphase abdominal CT dataset of 233 patients with hepatocellular carcinoma~\citep{bartnik2024waw}. Following a frozen registration-QC protocol, 548 phase pairs from 199 patients (196 arterial, 193 venous, and 159 delayed) are included in total. Cases with poor registration quality are excluded.

Volumes are resampled to 1.5 mm isotropic spacing. Intensity is standardized using a training-set mean of $-74.48$ HU and standard deviation of $319.06$ HU. All experiments are conducted on 8 NVIDIA GeForce RTX 3090 GPUs. Training uses $96^3$ patches, random affine transforms and flips, and 12 target-containing axial slices per volume. 
The model uses a six-stage residual U-Net as the encoder and a two-layer time MLP with a 64-dimensional hidden representation. We train for 1000 epochs with a per-GPU batch size of 4 using AdamW, an initial learning rate of $1\times10^{-4}$, weight decay $10^{-5}$, and cosine annealing to one tenth of the initial rate. Each volume contributes 12 target-containing axial slices per iteration. At inference, overlapping $96^3$ windows are combined with Gaussian blending at 0.5 overlap. We use $(\lambda_{\mathrm{rec}},\lambda_{\mathrm{grad}},\lambda_{\mathrm{in}},\lambda_{\mathrm{out}},\lambda_{\mathrm{seg}},\lambda_{\mathrm{temp}})=(1,1,0.05,5,2,2)$ and $\lambda_{\mathrm{adv}}=0.1$. 

\subsection{Baselines and metrics}

We compare with Pix2Pix~\citep{isola2017pix2pix}, MAFormer~\citep{chen2024maformer}, CFPS-Diff~\citep{zheng2025cfps}, and SMILE~\citep{liu2025smile}. All methods use the same training cohort and held-out MCT-LTDiag test split, with common source--target pairs and spatial preprocessing. Each baseline retains its intended architecture and training objective while its data interface is adapted to this common cohort. The categorical baselines generate the requested arterial, venous, or delayed phase. MAFormer uses three separately trained phase-specific models. \method{} instead receives the recorded acquisition time. We report MAE and RMSE in HU, soft-tissue-window PSNR (PSNR-ST) and SSIM, and CCC between predicted and real organ-level mean HU. 

Abdominal parenchyma contains liver, spleen, bilateral kidneys, pancreas, and bilateral adrenal glands. Abdominal vessels contain aorta, inferior vena cava, portal/splenic vein, bilateral iliac arteries, and bilateral iliac veins. Cardiothoracic vessels contain heart, pulmonary vein, left atrial appendage, and superior vena cava.

\section{Results}
\label{sec:results}

\subsection{Comparison with prior methods}

Table~\ref{tab:main} shows that \method{} is best on every reported metric and group. The improvements extend beyond large parenchymal organs to vessels, where enhancement changes rapidly with acquisition time. Cardiothoracic structures remain the most difficult group in absolute terms. These gains indicate better agreement of organ-level enhancement magnitude in addition to lower voxel error. Whole-abdomen CECT synthesis requires coordinated enhancement across organs and vessels with different temporal responses. A categorical phase label provides only a coarse description of this process: scans assigned to the same phase can differ in acquisition time, and different structures can exhibit different enhancement patterns at that time. This variability makes a shared phase label an incomplete description of the target appearance. \method{} addresses these demands by combining continuous-time conditioning with organ-aware modulation and residual enhancement rendering. Its improvements across all anatomical groups and metrics support this combined formulation for whole-abdomen synthesis, where both the magnitude and spatial distribution of enhancement must be modeled.

Figure~\ref{fig:qualitative-main} shows held-out arterial-liver,
venous-liver, and delayed-kidney examples. \method{} preserves the organ contour and surrounding context while concentrating lower error within the evaluated organs. The adjacent model without adversarial supervision provides a visual counterpart to the discriminator ablation, while the delayed example extends the comparison to late enhancement. These images illustrate the cohort-wide results in Table~\ref{tab:main}. Wider views and an additional venous-kidney example appear in Appendix~\ref{app:qualitative-examples}.

\subsection{External evaluation on WAW-TACE}

We test phase synthesis with the held out WAW-TACE dataset. The comparison results are shown in Table~\ref{tab:waw}. Measured post-injection times are unavailable, so \method{} is conditioned with the preregistered reference-time surrogates of 35, 75, and 150~s. \method{} has the lowest MAE, highest SSIM, and highest Mean-HU CCC in all three groups on this complete external cohort. 

\subsection{Ablation studies}

Removing the physiological temporal loss degrades all three metrics in every group (Table~\ref{tab:ablation}). The discriminator has a mixed effect. The complete model lowers MAE and improves CCC in all groups, but its parenchymal SSIM is lower than the model without the discriminator. The adjacent qualitative columns in Figure~\ref{fig:qualitative-main} show that both variants retain the same overall anatomy while differing locally in synthesized appearance. Together, these results are consistent with adversarial supervision changing local texture or intensity transitions. Replacing organ-routed modulation with one global time transform, and replacing Gaussian-weighted splatting with the direct residual decoder degrade metrics in every group. These results support both soft anatomical routing and structured residual splatting. Appendix~\ref{app:supp_results} gives phase-level comparisons.

Fixed phase centers yield lower MAE than recorded-time conditioning in both vascular groups. The reason is that elapsed post-injection time only partially describes the vascular enhancement state. Differences in patient physiology and contrast arrival can produce different enhancement levels at the same recorded delay, limiting the predictive value of a shared time parameterization. Continuous-time conditioning nevertheless allows the same model to be queried at multiple delays to inspect alternative enhancement states. The local oracle analysis in Table~\ref{tab:time} shows modest error reductions through target-guided time selection, supporting timing flexibility while indicating that it only partly accounts for the remaining synthesis error.

\subsection{Temporal sensitivity}

To evaluate synthesis at unobserved acquisition times, we train separate recorded-time and fixed-phase-center model pairs with targets in $[45,55)$ or $[50,60)$~s excluded from training. Each pair uses the same retained training data and settings. Evaluation results are shown in Table~\ref{tab:heldout}. These results show that the benefit at withheld times depends on the evaluated interval.

Table~\ref{tab:time} summarizes a local $\pm10$-s oracle search on MCT-LTDiag. The oracle selects the prediction with the lowest target-image error and is therefore an upper bound. This is physiologically plausible because vascular enhancement changes rapidly around the bolus. 

A key advance of \method{} is that a single model can synthesize CECT at arbitrary intermediate post-injection times, including timepoints without corresponding acquired targets in a patient's multiphase study. Figure~\ref{fig:temporal-main} visualizes this capability through dense queries between the sparsely observed phases. Each case provides one observed A, V, and D acquisition, while the displayed columns show six direct queries across the 10--400 s range together with denser ROI trajectories. Kidney enhancement develops and later decreases, liver parenchyma responds more gradually, and the combined aorta--IVC ROI is strongest at early queries and declines thereafter. These within-case trajectories demonstrate an organ-dependent conditioning response between the sparse observations.

Taken together, the results support acquisition time as a directly queryable
conditioning variable. The
organ-routing and decoder ablations further show that this temporal control is
most effective when it is spatially adapted to anatomy and expressed through a
structured residual field. Residual composition preserves the NCCT as the
anatomical base, while the dense queries reveal distinct kidney, liver, and
vascular responses between the sparsely observed phases.

\section{Conclusion}

We presented \method, a continuous-time NCCT-to-CECT synthesis framework that
separates anatomy from contrast enhancement. A predicted soft organ map routes
time-dependent feature modulation, and the resulting features directly parameterize
Gaussian-weighted splats for the residual contrast field. Reference-time
physiological ordering supplies additional temporal supervision from model
renderings. \method{} achieves the best performance, and produces organ-dependent
changes across dense temporal queries. These findings establish continuous
acquisition time and structured residual rendering as a promising formulation
for whole-abdomen CECT synthesis. Future work can focus on the continuous-time synthesis of abdomen tumors.

\subsection*{LLM Usage Statement}

OpenAI Codex was used to assist in developing and refining mathematical formulations in the Method section, analyzing and interpreting experimental results, and implementing and debugging research code. All AI-assisted content was reviewed and verified by the authors, who take full responsibility for the scientific accuracy, experimental validity, and reproducibility of this work.

\FloatBarrier

{
\small
\bibliographystyle{plainnat}
\bibliography{references}
}

\appendix
\section{Training Data and Implementation Details}
\label{app:training-data}

\subsection{Organ Classes}
Table~\ref{tab:label-map} gives the exact
mapping used in preprocessing, training, and evaluation. All classes
participate in soft anatomical routing. The marked subset $\mathcal{O}$ is
summed to gate the rendered contrast intensity and opacity.

\begin{table*}[t]
\caption{Segmentation label map used by the organ-routing head. ``Target''
indicates membership in the contrast-relevant subset $\mathcal{O}$ used by the
renderer gate.}
\label{tab:label-map}
\centering
\small
\setlength{\tabcolsep}{5pt}
\begin{tabular}{r l c @{
\hspace{14pt}} r l c}
\toprule
ID & Class & Target & ID & Class & Target \\
\midrule
0  & Background                     & --  & 22 & Prostate                         & --  \\
1  & Spleen                         & yes & 23 & Left kidney cyst                 & --  \\
2  & Right kidney                   & yes & 24 & Right kidney cyst                & --  \\
3  & Left kidney                    & yes & 25 & Heart                            & yes \\
4  & Gallbladder                    & --  & 26 & Aorta                            & yes \\
5  & Liver                          & yes & 27 & Pulmonary vein                   & yes \\
6  & Stomach                        & --  & 28 & Brachiocephalic trunk            & yes \\
7  & Pancreas                       & yes & 29 & Right subclavian artery          & yes \\
8  & Right adrenal gland            & yes & 30 & Left subclavian artery           & yes \\
9  & Left adrenal gland             & yes & 31 & Right common carotid artery      & yes \\
10 & Left upper lung lobe           & --  & 32 & Left common carotid artery       & yes \\
11 & Left lower lung lobe           & --  & 33 & Left brachiocephalic vein        & yes \\
12 & Right upper lung lobe          & --  & 34 & Right brachiocephalic vein       & yes \\
13 & Right middle lung lobe         & --  & 35 & Left atrial appendage            & yes \\
14 & Right lower lung lobe          & --  & 36 & Superior vena cava               & yes \\
15 & Esophagus                      & --  & 37 & Inferior vena cava               & yes \\
16 & Trachea                        & --  & 38 & Portal and splenic veins         & yes \\
17 & Thyroid gland                  & --  & 39 & Left iliac artery                & yes \\
18 & Small bowel                    & --  & 40 & Right iliac artery               & yes \\
19 & Duodenum                       & --  & 41 & Left iliac vein                  & yes \\
20 & Colon                          & --  & 42 & Right iliac vein                 & yes \\
21 & Urinary bladder                & --  &    &                                  &     \\
\bottomrule
\end{tabular}
\end{table*}

\subsection{Time Prediction}
Official UCSF metadata do not provide post-injection acquisition times. We
fit an XGBoost regressor on scans with recorded delays and apply it to the UCSF
targets. Its inputs are organ-level HU summary statistics and intensity ratios
derived from the aorta, portal vein, inferior vena cava, liver, spleen,
kidneys, gallbladder, and pancreas.

We evaluated the frozen regressor on the held-out MCT-LTDiag test split, whose
147 patients did not overlap the fitting records. The evaluation comprised 441
enhanced volumes, with 147 observations per phase. Across all phases, the
predicted times achieved an MAE of 14.91~s (95\% CI: 12.17--17.82) with the recorded times. Table~\ref{tab:time-prediction}
compares the predictor with fixed phase centers of 35, 75, and 150~s. The
predictor reduced overall MAE by 4.61~s, with the clearest improvement in the
more variable delayed acquisitions. Arterial and venous paired intervals
crossed zero.

\begin{table*}[t]
\caption{Acquisition-time prediction on held-out MCT-LTDiag. $\Delta$MAE is
the predictor MAE minus the fixed-center MAE; negative values favor the
predictor.}
\label{tab:time-prediction}
\centering
\small
\begin{tabular}{lrrr}
\toprule
Group & Predictor MAE (s) & Fixed-center MAE (s) & $\Delta$MAE [95\% CI] (s) \\
\midrule
Overall  & 14.91 & 19.52 & $-4.61$ [$-8.02$, $-1.13$] \\
Arterial & 4.35  & 4.60  & $-0.26$ [$-1.25$, 0.76] \\
Venous   & 9.90  & 8.90  & 1.00 [$-2.41$, 5.03] \\
Delayed  & 30.48 & 45.05 & $-14.57$ [$-22.33$, $-6.69$] \\
\bottomrule
\end{tabular}
\end{table*}

\begin{figure*}[t]
    \centering
    \includegraphics[width=\textwidth]{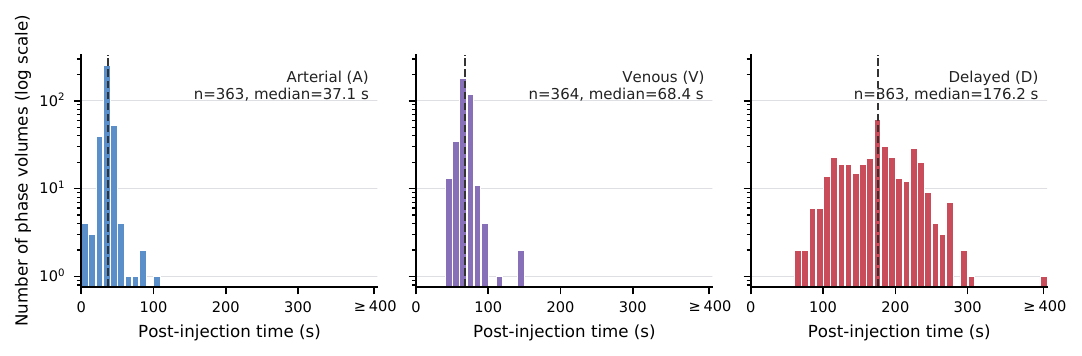}
    \caption{Recorded post-injection times in MCT-LTDiag training split. Dashed lines mark the phase medians. Counts use
    a logarithmic vertical scale. Values at or above the 400-s conditioning
    limit are collected in the terminal bin.}
    \label{fig:time-distribution}
\end{figure*}

Figure~\ref{fig:time-distribution} shows the officially recorded delay
metadata for MCT-LTDiag training split by phase.

\subsection{Image objective}
\label{app:training-objective}

Section~\ref{sec:method} defines the target-organ pixel set $\Omega_T$, the
sampled slice domain $\Omega$, and the masked reconstruction loss
$\mathcal{L}_1$. For direction $d\in\{x,y\}$, let
$\mathcal{V}_d=\{\mathbf{u}:\mathbf{u},\mathbf{u}+\mathbf{e}_d\in\Omega_T\}$.
The gradient-difference term is
\begin{equation}
\begin{aligned}
 \mathcal{L}_{\mathrm{grad}}={}&
 \sum_{d\in\{x,y\}}\frac{1}{|\mathcal{V}_d|}
 \sum_{\mathbf{u}\in\mathcal{V}_d}\\
 &\left|
 \left|\widehat{Y}_q(\mathbf{u}+\mathbf{e}_d)-\widehat{Y}_q(\mathbf{u})\right|
 \!-\!\left|Y_q(\mathbf{u}+\mathbf{e}_d)-Y_q(\mathbf{u})\right|
 \right|.
\end{aligned}
\end{equation}
The residual penalties are evaluated inside and outside the target anatomy:
\begin{align}
 \mathcal{L}_{\mathrm{sparse,in}} &=
 \frac{1}{|\Omega_T|}\sum_{\mathbf{u}\in\Omega_T}
 \left|\widehat{\Delta C}_{\theta,q}(\mathbf{u})\right|, \\
 \mathcal{L}_{\mathrm{sparse,out}} &=
 \frac{1}{|\Omega\setminus\Omega_T|}
 \sum_{\mathbf{u}\in\Omega\setminus\Omega_T}
 \left|\widehat{\Delta C}_{\theta,q}(\mathbf{u})\right|.
\end{align}
For ground-truth class label $m(\mathbf{u})$, the organ-map head uses
\begin{equation}
 \mathcal{L}_{\mathrm{seg}}=-\frac{1}{|\Omega|}
 \sum_{\mathbf{u}\in\Omega}\log S_{m(\mathbf{u})}(\mathbf{u}).
\end{equation}
For adversarial supervision, the generator minimizes the mean squared error
between the PatchGAN output and an all-one patch map.

\FloatBarrier

\section{Supplementary Results}
\label{app:supp_results}

Table~\ref{tab:appendix-flowseed-ci} reports patient-bootstrap intervals for the
aggregate \method{} results. 

\begin{table*}[t]
\caption{Aggregate \method{} results with patient-cluster bootstrap 95\% confidence intervals.}
\label{tab:appendix-flowseed-ci}
\centering
\resizebox{\textwidth}{!}{%
\begin{tabular}{llcccc}
\toprule
Dataset & Anatomical group & MAE (HU) $\downarrow$ & Bias (HU) $\rightarrow 0$ & SSIM $\uparrow$ & Mean-HU CCC $\uparrow$ \\
\midrule
MCT-LTDiag & Parenchyma & 42.50 [38.82, 46.62] & 3.94 [$-1.70$, 9.92] & 0.569 [0.538, 0.597] & 0.270 [0.184, 0.354] \\
MCT-LTDiag & Abd. vessels & 49.41 [44.70, 53.87] & 7.75 [$-0.24$, 15.71] & 0.632 [0.592, 0.675] & 0.320 [0.254, 0.396] \\
MCT-LTDiag & Cardiothoracic & 77.83 [72.63, 83.28] & $-28.33$ [$-38.41$, $-17.92$] & 0.529 [0.495, 0.561] & 0.282 [0.210, 0.345] \\
\midrule
WAW-TACE & Parenchyma & 30.09 [28.91, 31.40] & 8.28 [6.14, 10.47] & 0.657 [0.644, 0.669] & 0.561 [0.506, 0.622] \\
WAW-TACE & Abd. vessels & 162.61 [116.75, 213.36] & 121.41 [74.63, 174.15] & 0.767 [0.725, 0.807] & 0.058 [0.007, 0.191] \\
WAW-TACE & Cardiothoracic & 87.64 [75.67, 100.96] & 50.43 [38.29, 64.05] & 0.847 [0.830, 0.862] & 0.287 [0.207, 0.452] \\
\bottomrule
\end{tabular}}
\end{table*}

Table~\ref{tab:appendix-mct-phase} separates the main MCT-LTDiag comparison by
target phase. 

\begin{table*}[t]
\caption{Phase-stratified MCT-LTDiag results. Each entry is MAE (HU) / SSIM / Mean-HU CCC. Metrics are macro-averaged over organs within each anatomical group. Best and second-best values within each metric, phase, and anatomical group are bold and underlined, respectively.}
\label{tab:appendix-mct-phase}
\centering
\begin{tabular}{clccc}
\toprule
Phase & Method & Parenchyma & Abd. vessels & Cardiothoracic \\
\midrule
A & Pix2Pix & 181.26 / 0.147 / 0.007 & 173.76 / 0.234 / 0.010 & 237.65 / 0.155 / 0.033 \\
A & SMILE & 109.20 / 0.388 / 0.012 & 123.45 / 0.455 / 0.014 & 166.63 / 0.357 / 0.070 \\
A & MAFormer & \underline{47.52} / 0.461 / \textbf{0.244} & \underline{78.93} / 0.445 / 0.041 & \underline{121.14} / 0.363 / \underline{0.072} \\
A & CFPS-Diff & 53.93 / \underline{0.494} / 0.214 & 83.92 / \underline{0.510} / \underline{0.045} & 138.30 / \underline{0.428} / 0.070 \\
A & \textbf{FlowSeed} & \textbf{43.27} / \textbf{0.562} / \underline{0.234} & \textbf{60.99} / \textbf{0.625} / \textbf{0.120} & \textbf{108.99} / \textbf{0.480} / \textbf{0.178} \\
\midrule
V & Pix2Pix & 145.76 / 0.223 / 0.025 & 164.47 / 0.254 / 0.012 & 182.73 / 0.204 / \underline{0.011} \\
V & SMILE & 97.56 / 0.423 / 0.051 & 89.21 / 0.443 / $-0.065$ & 118.96 / 0.432 / 0.002 \\
V & MAFormer & 50.22 / 0.436 / $-0.023$ & 57.80 / 0.478 / $-0.039$ & \textbf{68.37} / 0.435 / 0.010 \\
V & CFPS-Diff & \underline{47.72} / \underline{0.549} / \textbf{0.198} & \underline{52.92} / \underline{0.618} / \underline{0.056} & 85.07 / \underline{0.498} / 0.003 \\
V & \textbf{FlowSeed} & \textbf{42.13} / \textbf{0.576} / \underline{0.174} & \textbf{46.73} / \textbf{0.646} / \textbf{0.063} & \underline{69.32} / \textbf{0.543} / \textbf{0.054} \\
\midrule
D & Pix2Pix & 163.22 / 0.157 / 0.010 & 116.49 / 0.253 / 0.062 & 284.99 / 0.073 / 0.022 \\
D & SMILE & 92.04 / 0.414 / 0.105 & 66.71 / 0.444 / $-0.023$ & 89.25 / 0.432 / 0.116 \\
D & MAFormer & \underline{47.71} / 0.456 / 0.158 & 48.39 / 0.482 / 0.002 & \underline{60.75} / 0.460 / 0.117 \\
D & CFPS-Diff & 47.98 / \underline{0.524} / \underline{0.235} & \underline{45.63} / \underline{0.588} / \underline{0.105} & 71.18 / \underline{0.492} / \underline{0.131} \\
D & \textbf{FlowSeed} & \textbf{42.09} / \textbf{0.569} / \textbf{0.245} & \textbf{40.51} / \textbf{0.626} / \textbf{0.132} & \textbf{55.18} / \textbf{0.563} / \textbf{0.284} \\
\bottomrule
\end{tabular}
\end{table*}

Table~\ref{tab:appendix-waw-phase} gives the WAW-TACE comparison by target
phase.

\begin{table*}[t]
\caption{Phase-stratified WAW-TACE results on the frozen 548-volume cohort. Each entry is MAE (HU) / SSIM / Mean-HU CCC. Best and second-best values within each metric, phase, and anatomical group are bold and underlined, respectively.}
\label{tab:appendix-waw-phase}
\centering
\begin{tabular}{clccc}
\toprule
Phase & Method & Parenchyma & Abd. vessels & Cardiothoracic \\
\midrule
A & Pix2Pix & 51.91 / 0.506 / 0.179 & 212.39 / 0.668 / 0.159 & 168.75 / 0.708 / 0.062 \\
A & SMILE & 81.97 / 0.522 / 0.164 & \underline{143.44} / \underline{0.733} / \underline{0.391} & \underline{107.32} / \underline{0.768} / \textbf{0.364} \\
A & MAFormer & \underline{42.66} / 0.527 / \underline{0.393} & 199.95 / 0.635 / 0.217 & 154.62 / 0.676 / 0.107 \\
A & CFPS-Diff & 49.17 / \underline{0.538} / 0.162 & 270.18 / 0.410 / 0.026 & 227.57 / 0.401 / $-0.002$ \\
A & \textbf{FlowSeed} & \textbf{33.12} / \textbf{0.647} / \textbf{0.508} & \textbf{121.18} / \textbf{0.796} / \textbf{0.434} & \textbf{86.13} / \textbf{0.851} / \underline{0.356} \\
\midrule
V & Pix2Pix & 56.14 / 0.364 / 0.032 & 258.62 / 0.480 / $-0.035$ & 160.93 / 0.548 / 0.061 \\
V & SMILE & 59.10 / 0.538 / 0.269 & \underline{177.12} / \underline{0.703} / \underline{0.083} & \underline{91.48} / \underline{0.752} / \underline{0.480} \\
V & MAFormer & \underline{42.33} / 0.494 / \underline{0.346} & 234.20 / 0.623 / $-0.011$ & 135.03 / 0.690 / 0.111 \\
V & CFPS-Diff & 46.92 / \underline{0.563} / 0.198 & 304.15 / 0.412 / $-0.003$ & 214.37 / 0.424 / 0.014 \\
V & \textbf{FlowSeed} & \textbf{29.80} / \textbf{0.665} / \textbf{0.471} & \textbf{151.45} / \textbf{0.777} / \textbf{0.091} & \textbf{66.55} / \textbf{0.864} / \textbf{0.489} \\
\midrule
D & Pix2Pix & 98.42 / 0.297 / $-0.103$ & 340.28 / 0.382 / $-0.066$ & 226.46 / 0.415 / 0.020 \\
D & SMILE & 64.28 / 0.556 / 0.243 & \underline{259.97} / \underline{0.614} / \textbf{0.002} & \underline{145.58} / \underline{0.689} / \underline{0.204} \\
D & MAFormer & \underline{34.58} / 0.538 / \underline{0.423} & 297.12 / 0.573 / $-0.046$ & 174.95 / 0.653 / 0.059 \\
D & CFPS-Diff & 44.88 / \underline{0.570} / 0.232 & 355.34 / 0.392 / $-0.015$ & 245.29 / 0.408 / 0.011 \\
D & \textbf{FlowSeed} & \textbf{26.70} / \textbf{0.658} / \textbf{0.508} & \textbf{232.31} / \textbf{0.717} / \underline{0.001} & \textbf{115.84} / \textbf{0.821} / \textbf{0.216} \\
\bottomrule
\end{tabular}
\end{table*}

\section{Full-View Qualitative Comparisons}
\label{app:qualitative-examples}

\begin{figure*}[!ht]
    \centering
    \includegraphics[width=\textwidth]{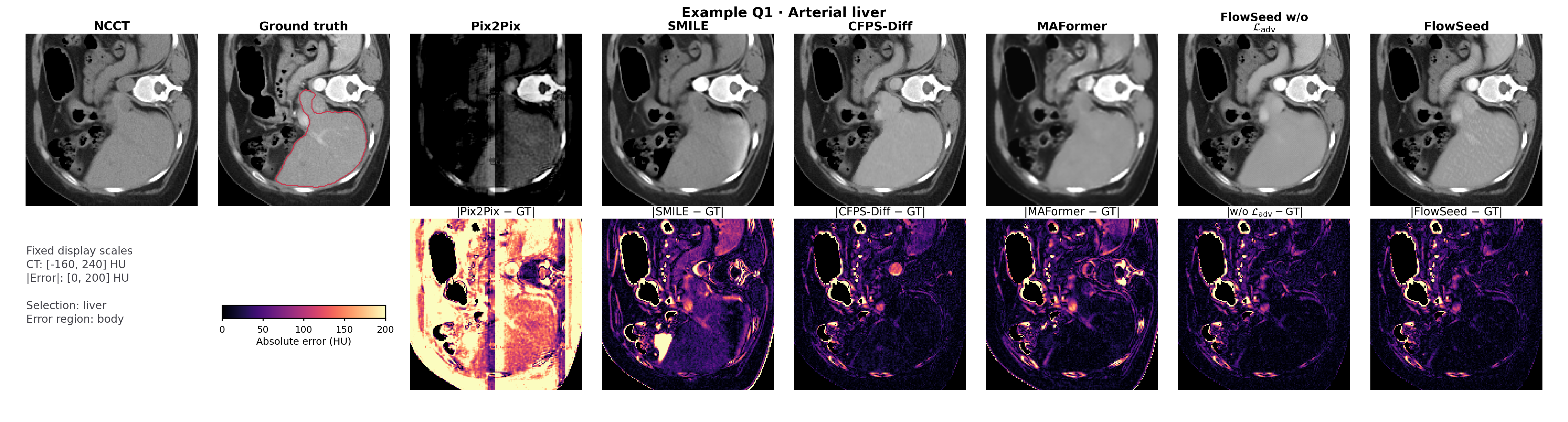}
    \vspace{1mm}
    \includegraphics[width=\textwidth]{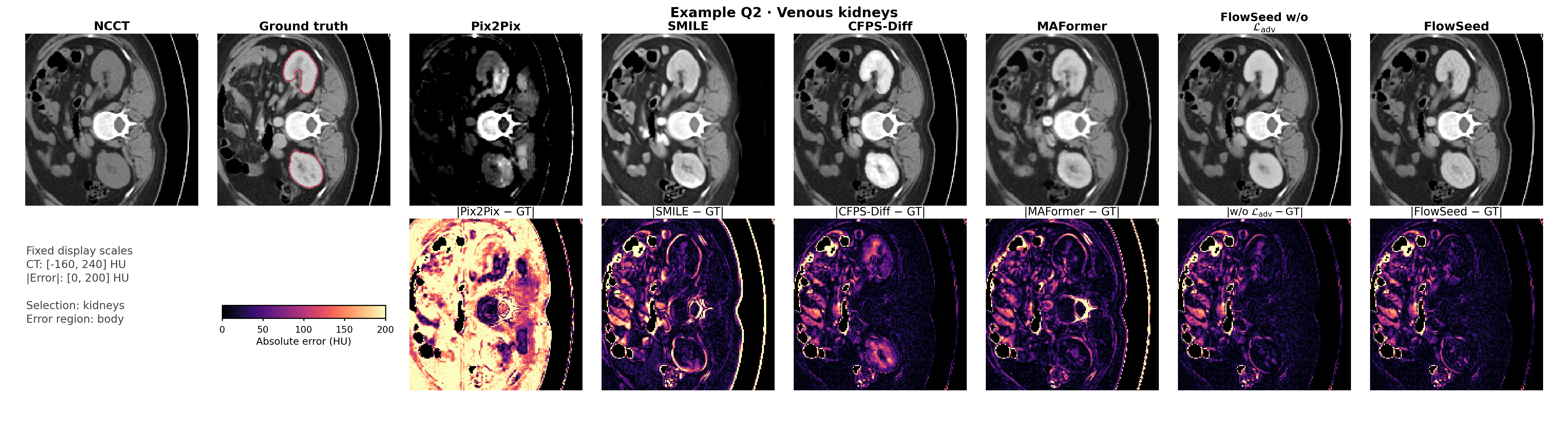}
    \caption{Full-view qualitative comparisons for arterial liver Example Q1
    (top) and venous kidneys Example Q2 (bottom).}
    \label{fig:qualitative-q1-q2}
\end{figure*}

\begin{figure*}[p]
    \centering
    \includegraphics[width=\textwidth]{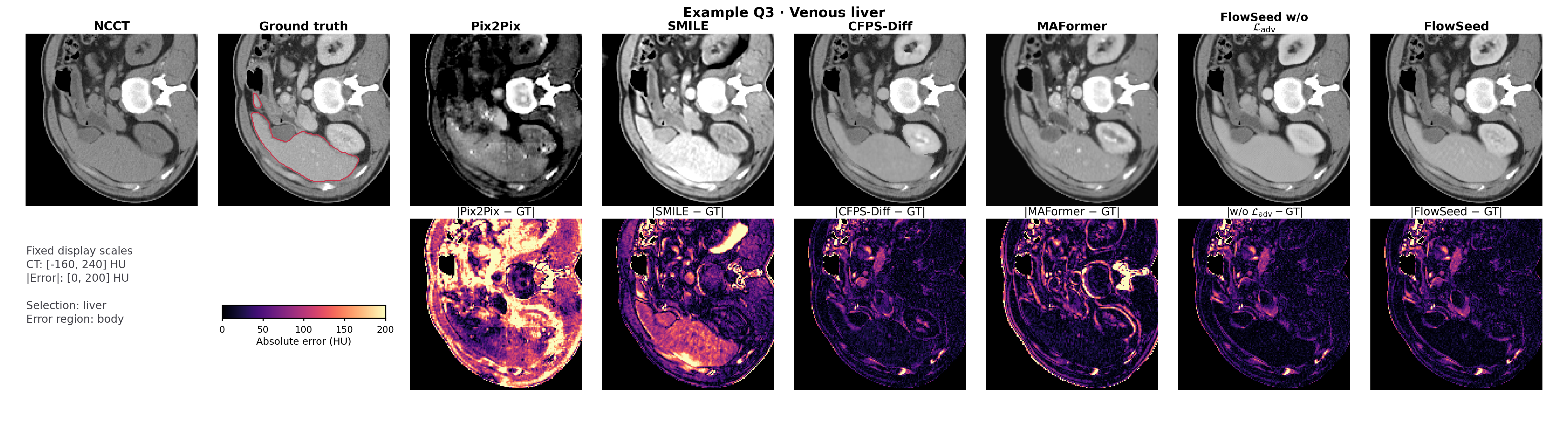}
    \vspace{1mm}
    \includegraphics[width=\textwidth]{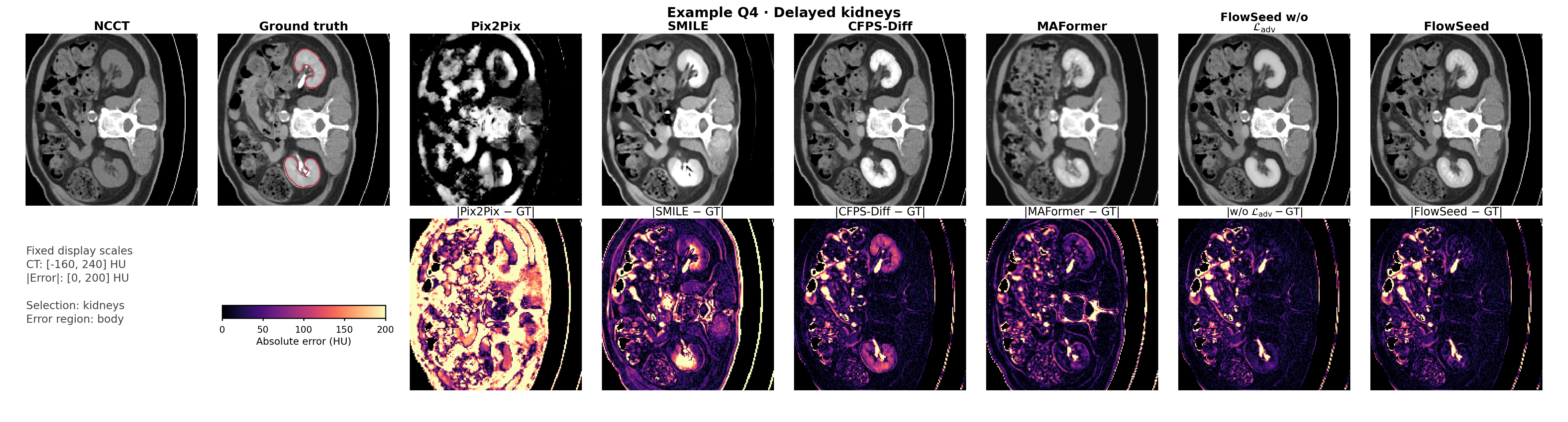}
    \caption{Full-view qualitative comparisons for venous liver Example Q3
    (top) and delayed kidneys Example Q4 (bottom).}
    \label{fig:qualitative-q3-q4}
\end{figure*}

Figures~\ref{fig:qualitative-q1-q2} and~\ref{fig:qualitative-q3-q4} retain the
wider anatomical context for the examples for visual
inspection. Q1, Q3, and Q4 correspond to the organ-centered comparisons in
Figure~\ref{fig:qualitative-main}.

\clearpage
\section{Additional Dense Temporal Queries}
\label{app:temporal-examples}

\begin{figure*}[!ht]
    \centering
    \includegraphics[width=\textwidth]{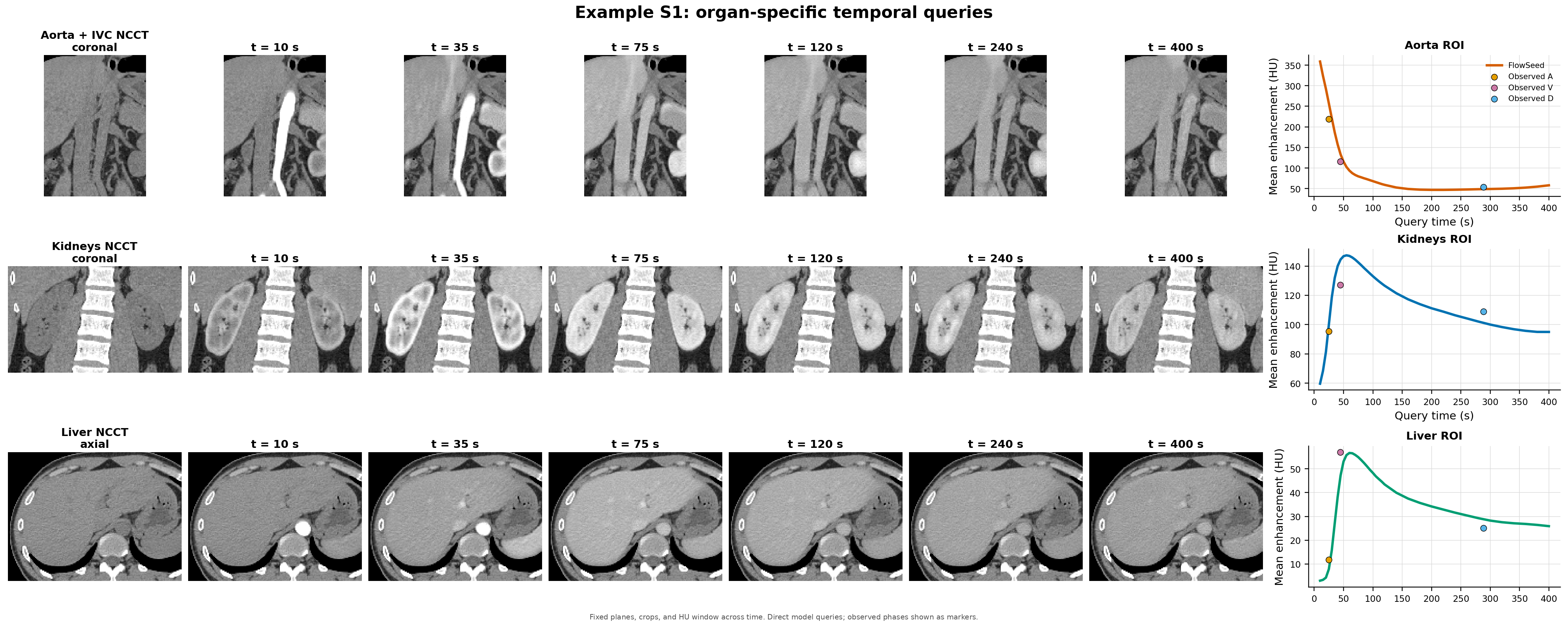}
    \vspace{1mm}
    \includegraphics[width=\textwidth]{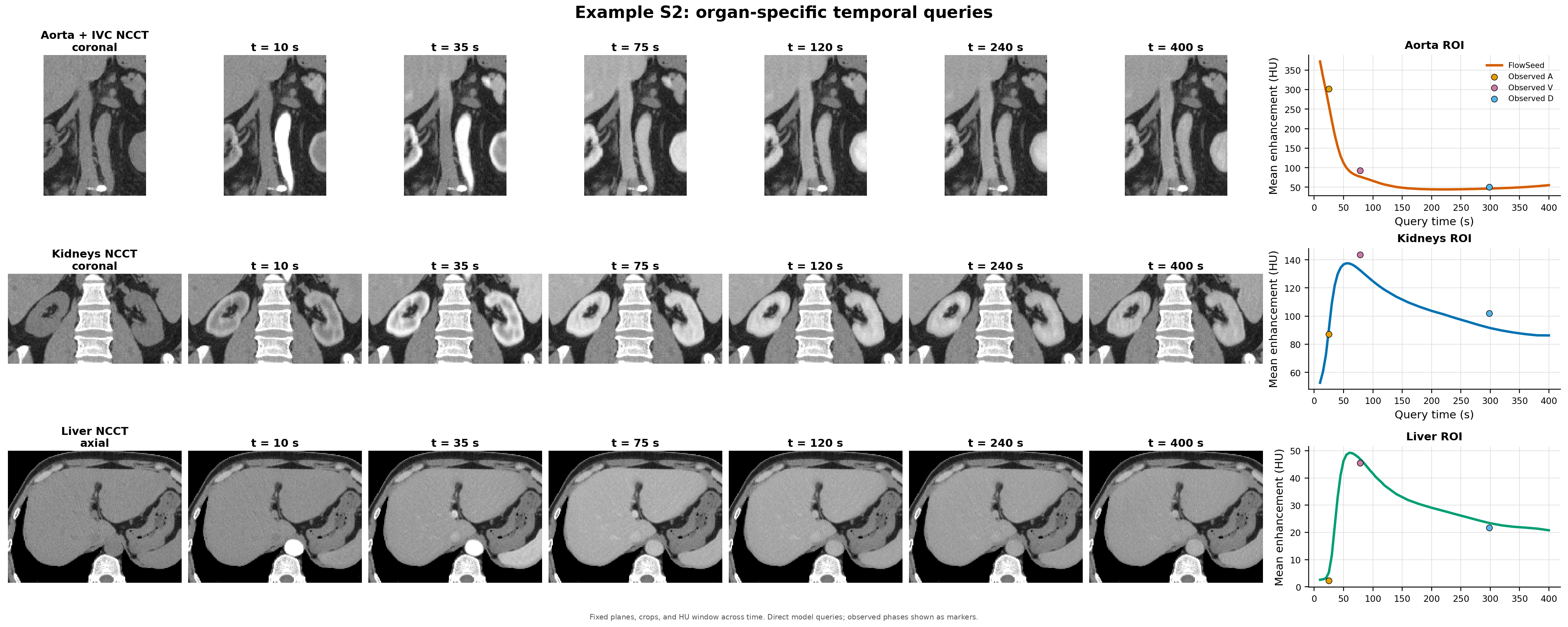}
    \caption{Additional dense temporal queries for Examples S1 (top) and S2
    (bottom).}
    \label{fig:temporal-s1-s2}
\end{figure*}

\begin{figure*}[p]
    \centering
    \includegraphics[width=\textwidth]{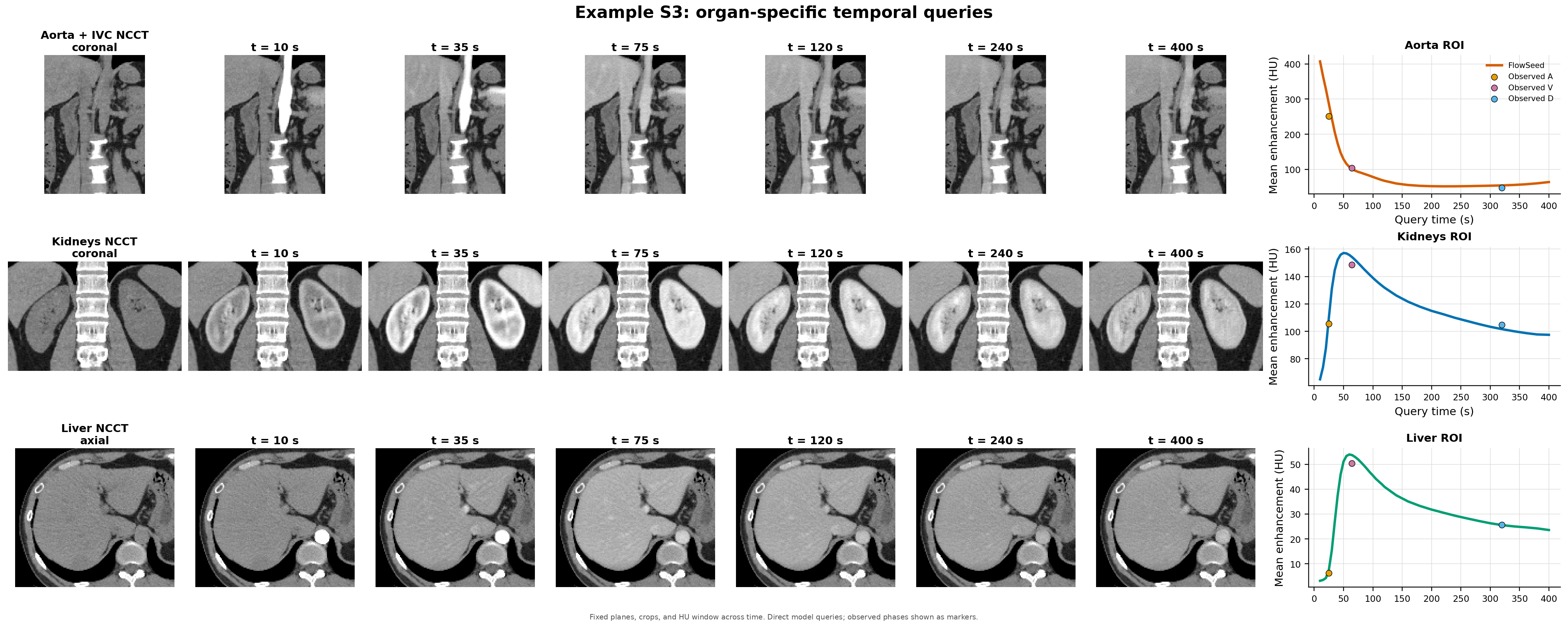}
    \vspace{1mm}
    \includegraphics[width=\textwidth]{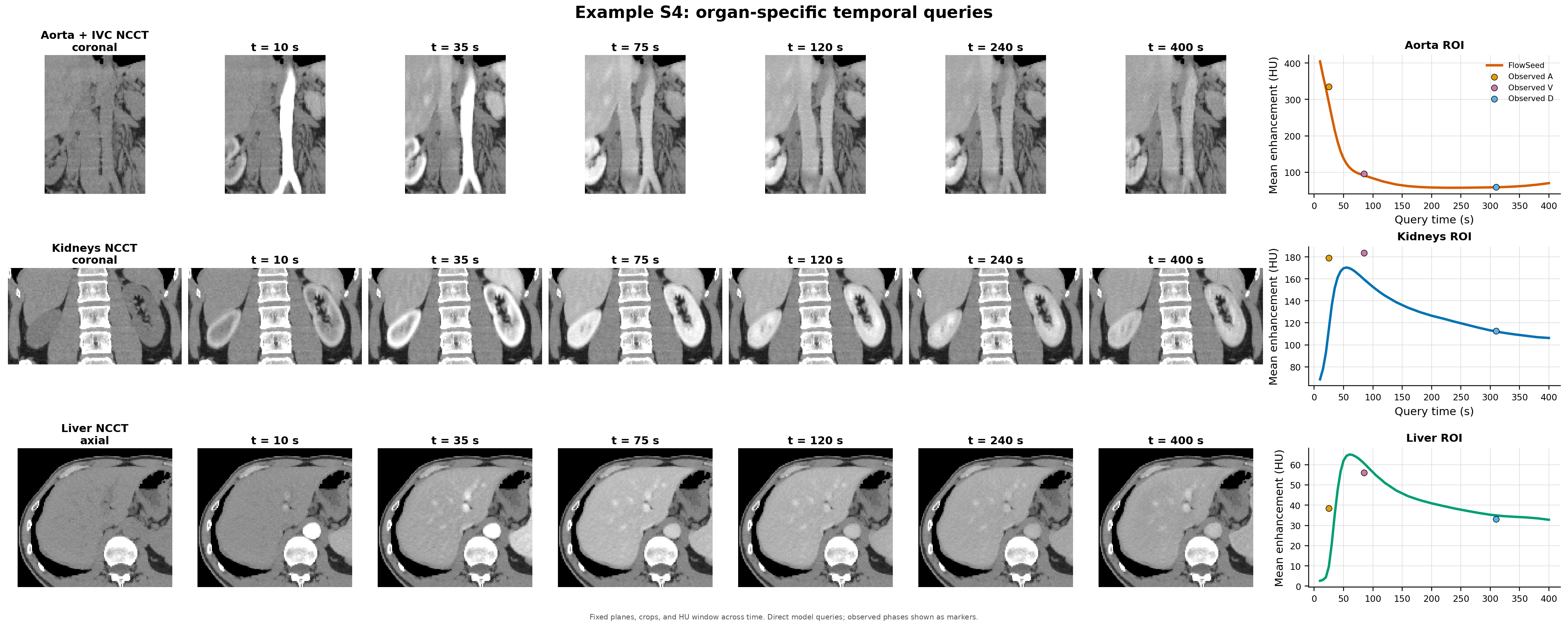}
    \caption{Additional dense temporal queries for Examples S3 (top) and S4
    (bottom).}
    \label{fig:temporal-s3-s4}
\end{figure*}

\begin{figure*}[p]
    \centering
    \includegraphics[width=\textwidth]{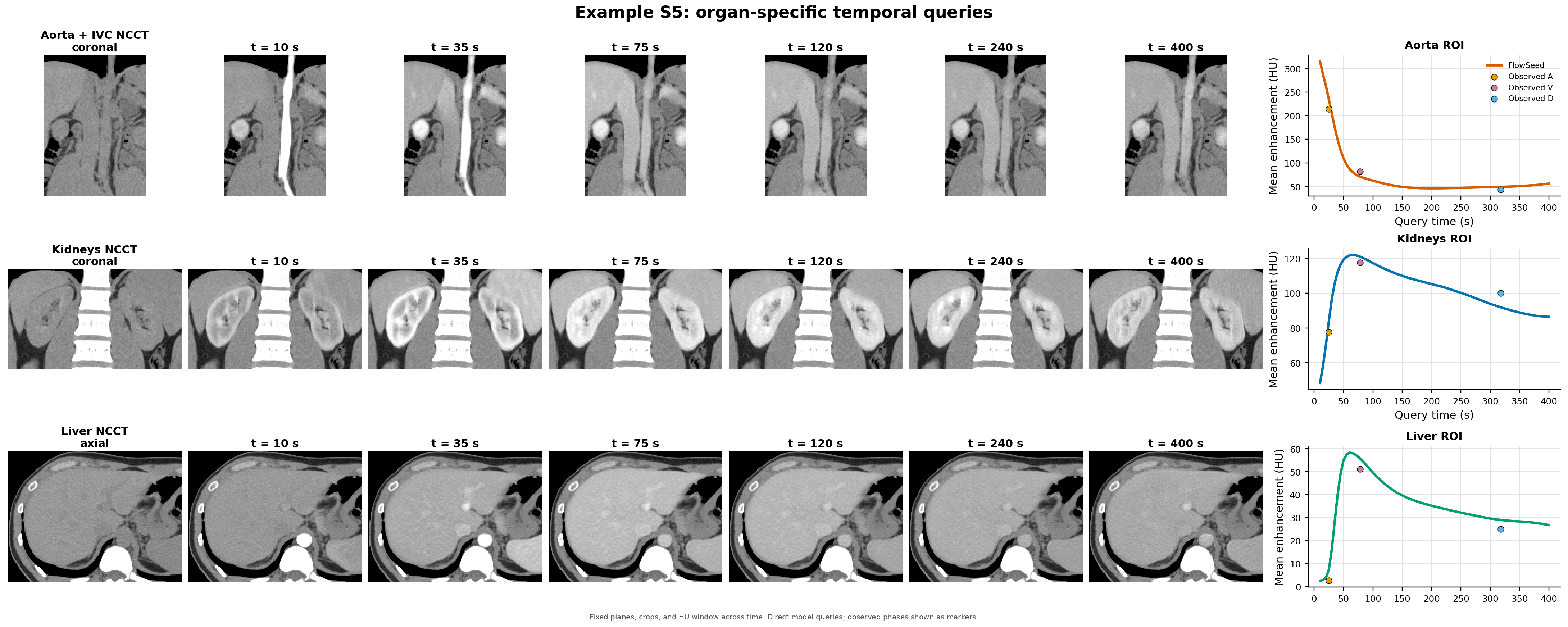}
    \vspace{1mm}
    \includegraphics[width=\textwidth]{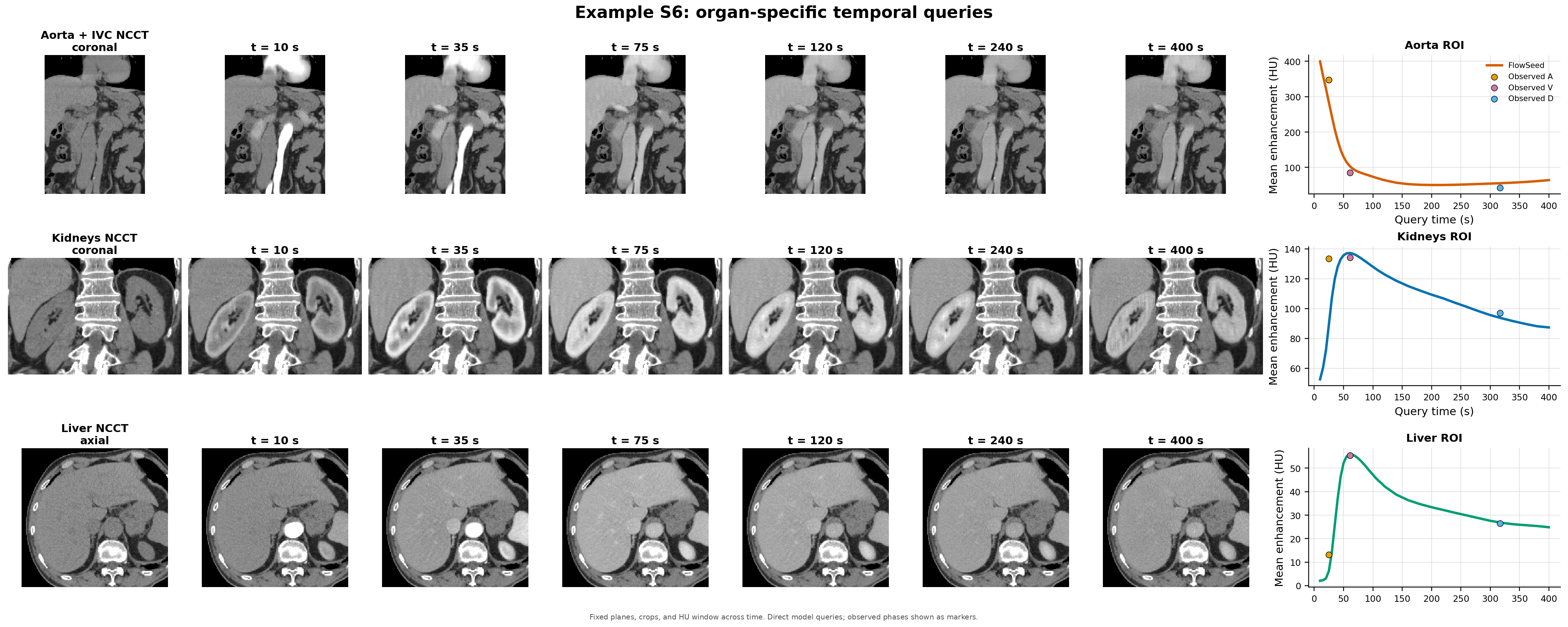}
    \caption{Additional dense temporal queries for Examples S5 (top) and S6
    (bottom).}
    \label{fig:temporal-s5-s6}
\end{figure*}

\begin{figure*}[p]
    \centering
    \includegraphics[width=\textwidth]{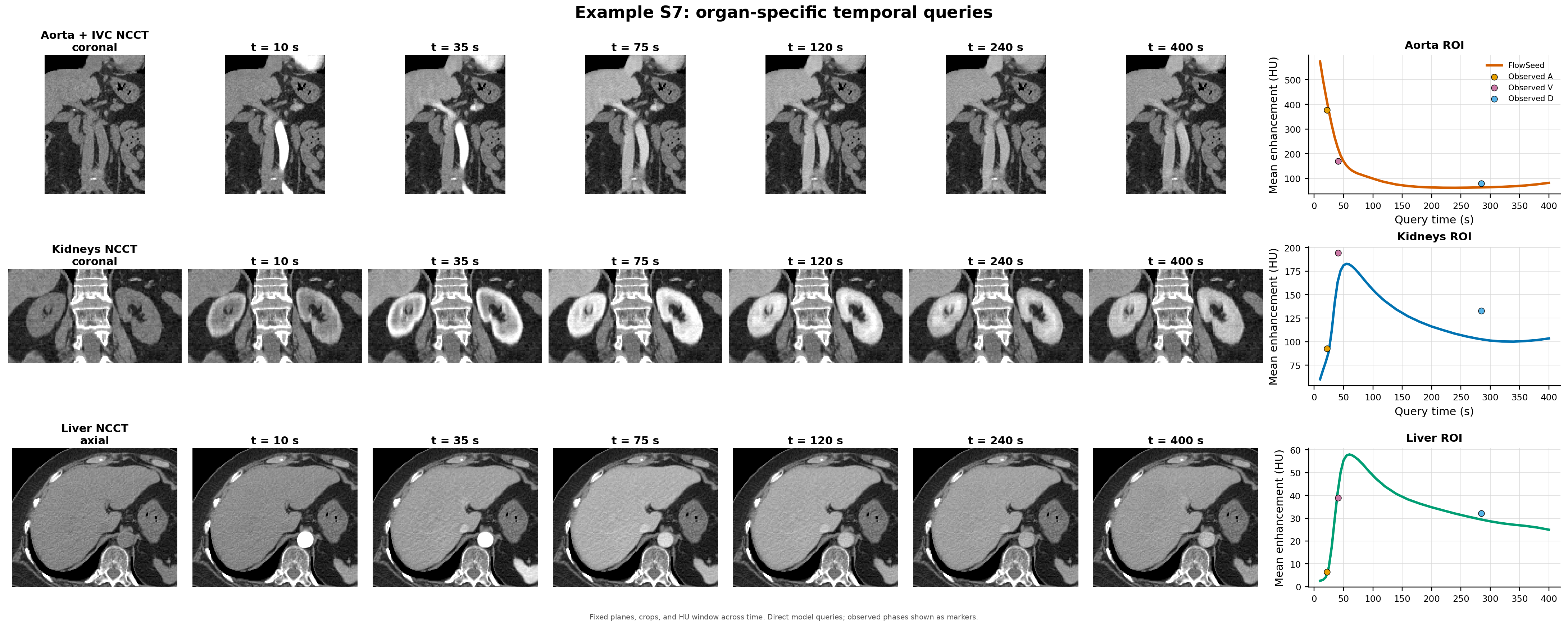}
    \vspace{1mm}
    \includegraphics[width=\textwidth]{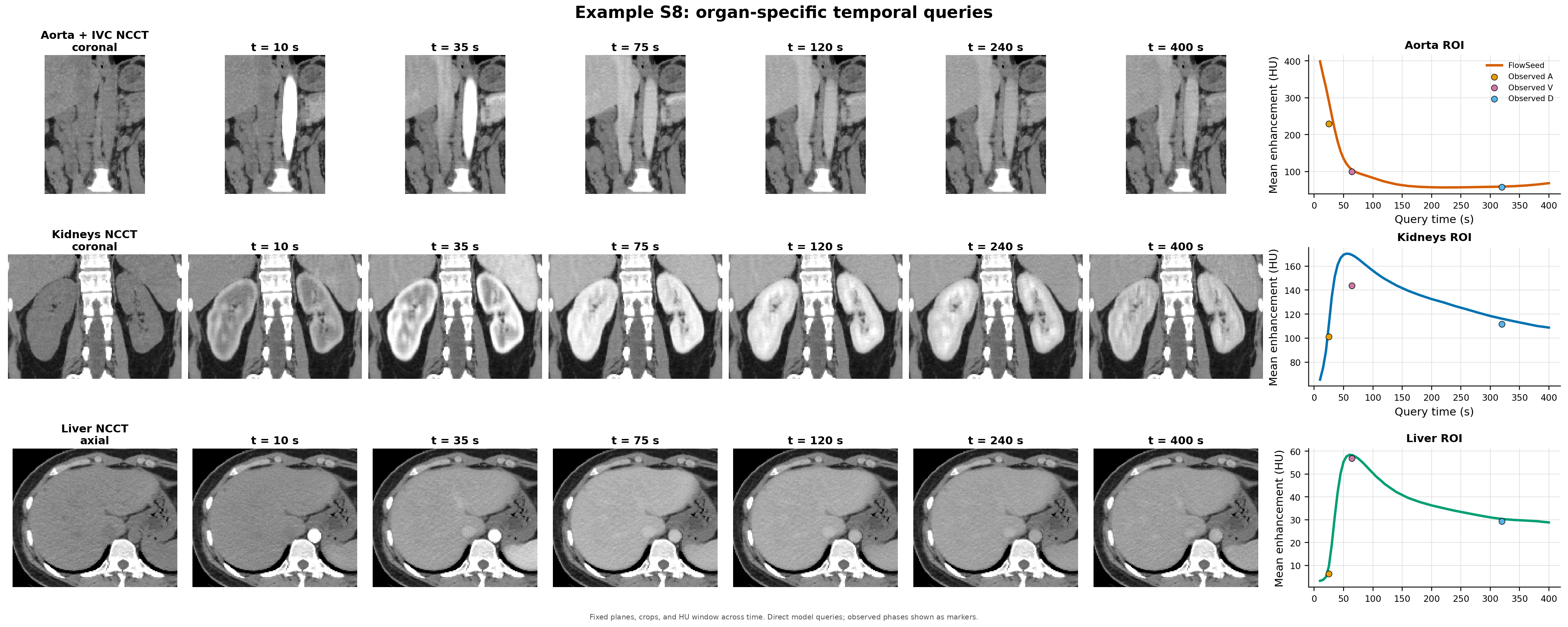}
    \caption{Additional dense temporal queries for Examples S7 (top) and S8
    (bottom).}
    \label{fig:temporal-s7-s8}
\end{figure*}

\begin{figure*}[p]
    \centering
    \includegraphics[width=\textwidth]{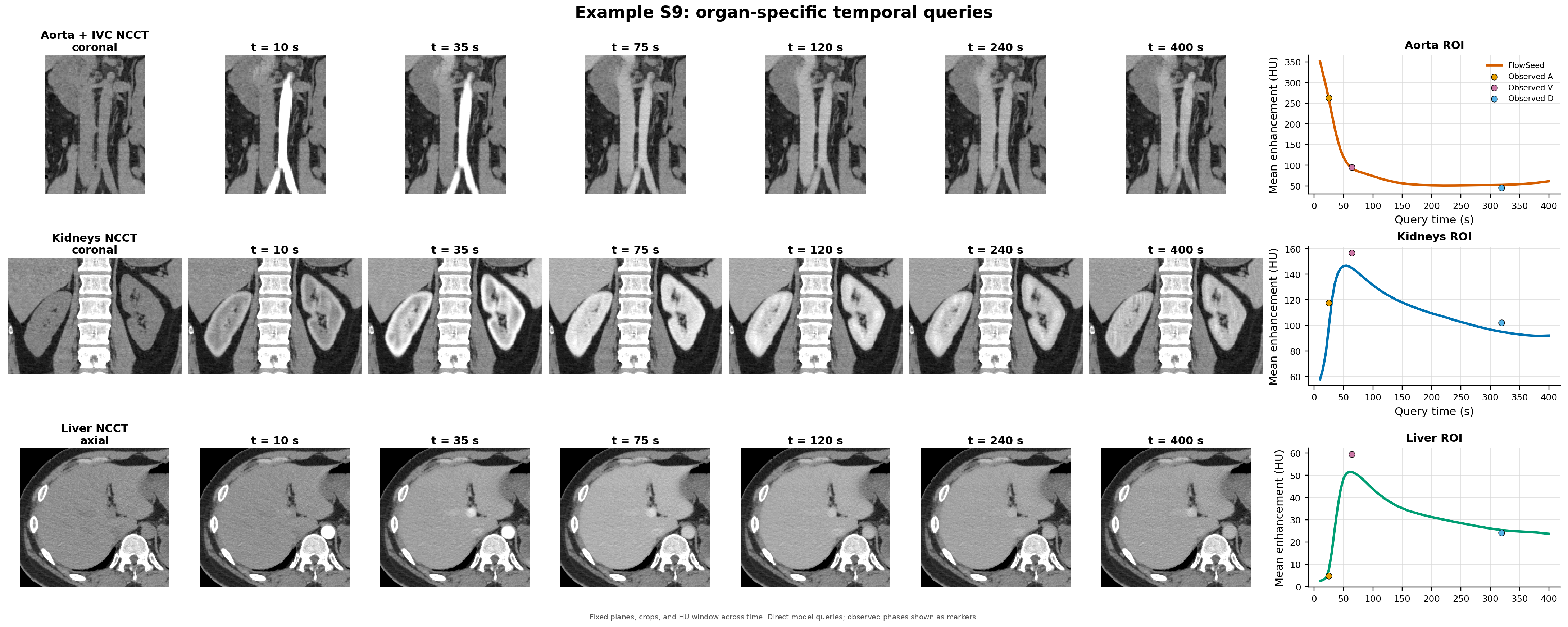}
    \vspace{1mm}
    \includegraphics[width=\textwidth]{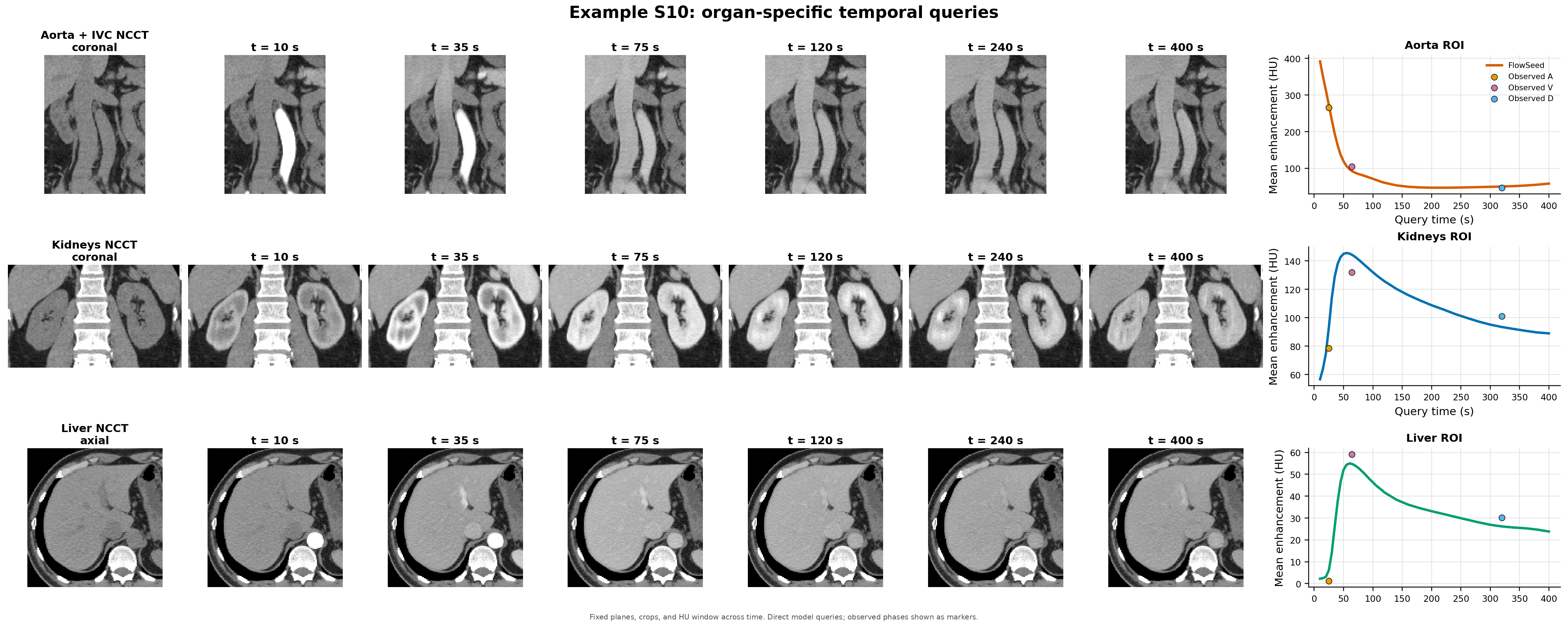}
    \caption{Additional dense temporal queries for Examples S9 (top) and S10
    (bottom).}
    \label{fig:temporal-s9-s10}
\end{figure*}

Figures~\ref{fig:temporal-s1-s2}--\ref{fig:temporal-s9-s10} show ten
representative examples for anatomical visibility. These examples
illustrate organ-dependent dense query behavior between the
sparsely observed phases.

\end{document}